\documentclass[12pt]{article}

\usepackage[english]{babel}

\usepackage[a4paper,top=2cm,bottom=2cm,left=3cm,right=3cm,marginparwidth=1.75cm]{geometry}

\usepackage{amsmath}
\usepackage{graphicx}
\usepackage{yfonts}
\usepackage{amssymb}
\usepackage{amsthm,bm}
\usepackage{comment}
\usepackage{bbm}
\usepackage{mathtools}
\newtheorem{thm}{Theorem}[section]
\newtheorem{co}[thm]{Corollary}
\newtheorem{lem}[thm]{Lemma}

\newtheorem{assumption}[thm]{Assumption}

\newtheorem{definition}[thm]{Definition}

\newtheorem{example}[thm]{Example}

\newtheorem{remark}[thm]{Remark}

\usepackage[colorlinks=true, allcolors=blue]{hyperref}

\newcommand{\E}{\mathbb{E}}

\newcommand{\R}{\mathbb R}
\newcommand{\N}{\mathbb{N}}

\newcommand{\bgamma}{\boldsymbol{\gamma}}
\newcommand{\Cov}{\operatorname{Cov}}

\title{Feedback Capacity of ARMA Gaussian Channels: A Hermite Interpolation Approach}
\author{\footnotesize \centering\begin{tabular}{ccc}
Jun Su & Guangyue Han\\
The University of Hong Kong&The University of Hong Kong\\
 email:  junsu@hku.hk & email:  ghan@hku.hk\\
\end{tabular}}
\begin{document}
\maketitle

\begin{abstract}
We study higher-order Schalkwijk--Kailath (SK) linear feedback schemes for discrete-time additive Gaussian channels with stationary, causally invertible autoregressive moving-average noise of order $(p, q)$, denoted by ARMA$(p, q)$. In an order-$d$ scheme SK$(d)$, a $d$-dimensional standard Gaussian message vector generates a scalar message process via a $d$th-order real linear recurrence, and at each step the transmitter sends the minimum mean-square error (MMSE) innovation of the current message symbol given past channel outputs. A scheme is called genuine if all $d$ characteristic roots lie strictly outside the closed unit disk. For every genuine $\mathrm{SK}(d)$ scheme, we prove that the mutual information rate equals the logarithm of the product of the root moduli, and we characterize its asymptotic average input power both via a discrete-time Lyapunov equation and via a minimum-energy Hermite interpolation problem in the Hardy space $H^2$; both characterizations accommodate arbitrary root multiplicities, and the Lyapunov characterization specializes to an explicit Cauchy-matrix quadratic form when the roots are distinct. For any nonwhite ARMA$(p, q)$ channel with order $k = \max \{ p, q \} \ge 1$ and every power constraint $P > 0$, we prove that a genuine SK$(r)$ scheme of some order $1 \le r \le k$, constructed from the zeros of the inner factor of the optimal noise-to-output transfer function, attains the exact feedback capacity. Moreover, for every prescribed order $d \ge k$, the supremum of the mutual information rates achievable by genuine SK$(d)$ schemes equals the feedback capacity.

\end{abstract}


\section{Introduction}\label{sec:introduction}
Understanding the capacity of additive colored Gaussian noise channels with noiseless feedback remains a central problem in information theory. While noiseless feedback does not increase the capacity of the additive white Gaussian noise (AWGN) channel, it enables remarkably simple linear coding architectures: the classical Schalkwijk--Kailath (SK) scheme achieves feedback capacity of the AWGN channel by iteratively transmitting the minimum mean-square error (MMSE) innovation of a Gaussian message given the receiver's past observations~\cite{schalkwijk1966coding}. For the stationary Gaussian channels considered here, a nonconstant noise power spectral density implies that feedback capacity strictly exceeds the nonfeedback capacity~\cite[Cor.~4.3]{kim2010feedback}. Cover and Pombra~\cite{cover1989gaussian} characterized the finite-block Gaussian feedback capacity via a covariance optimization, and Kim~\cite[Thm.~3.2]{kim2010feedback} obtained a stationary variational characterization in terms of a feedback filter and an independent input spectrum. Early linear feedback generalizations of the SK scheme to colored Gaussian noise were pioneered by Butman~\cite{butman1969,butman1976linear}, and determining how much of the feedback capacity can be achieved by structured linear feedback schemes remains of considerable interest.

The role of the independent component is central to the construction of optimal linear schemes. Kim \cite[Prop. 5.1 and Sec. VI]{kim2010feedback} described a finite-order structure for autoregressive moving-average (ARMA) noise and a multidimensional refinement scheme. Derpich and Østergaard \cite{derpich2022comments} identified a gap in the proof of \cite[Cor. 4.4]{kim2010feedback} that also affects the original arguments for these results. For nonwhite rational spectra bounded away from zero, Su, Xu, and Han \cite[Cor. 2.5]{su2026hardy} established that the mixed variational problem has a unique maximizer and that its independent input spectrum vanishes. We use this attainment and uniqueness result in Section~\ref{sec:feedback_capacity_optimality}.

Several representations help relate linear feedback coding to the noise spectrum. Building on the control-theoretic framework of Elia~\cite{elia2004bode}, J.~Liu and Elia~\cite[Prop.~6]{liu2014convergence} expressed the information rate through the unstable eigenvalues and the power through a steady-state estimation covariance for prescribed encoder dynamics satisfying their observability and spectral assumptions. T. Liu and Han \cite{liu2019feedback} studied a rational parametrization of the optimal filter that accounts for zero multiplicities. Sabag, Kostina, and Hassibi \cite{sabag2023feedback} developed a state-space formulation for Gaussian channels with memory. Fay and Sabag \cite{fay2026feedback} used the active modes of an optimizer to construct a generalized Schalkwijk--Kailath scheme with a finite-message reliability guarantee.

Recently, Su, Han, and Shamai~\cite{Su2026Generalized} introduced a second-order extension of the SK scheme, referred to as $\mathrm{SK}(2)$, in which the scalar message process evolves according to a real linear recurrence of order two. For stationary autoregressive (AR) Gaussian noise, they characterized the supremum of the information rates achievable by genuine $\mathrm{SK}(2)$ schemes under an average power constraint~\cite[Thm.~3.1]{Su2026Generalized} and related it to the full second-order class \cite[Cor. 3.5]{Su2026Generalized}. For an interleaved family of $\mathrm{AR}(2)$ Gaussian channels, they further demonstrated that higher-order message dynamics can better match the spectral structure of colored noise: a genuine $\mathrm{SK}(2)$ scheme achieves the feedback capacity and strictly outperforms the best first-order scheme at every positive power level~\cite[Prop.~3.9]{Su2026Generalized}.

In this paper, we extend the SK(2) framework of~\cite{Su2026Generalized} to arbitrary recurrence order $d \ge 1$ over general stationary, invertible ARMA$(p, q)$ Gaussian channels and establish the feedback capacity optimality of higher-order SK schemes. First, for every genuine SK$(d)$ scheme, whose $d$ characteristic roots lie strictly outside the closed unit disk, allowing arbitrary root multiplicities and nonreal conjugate pairs, we derive the exact mutual information rate and characterize the asymptotic average input power through a discrete-time Lyapunov equation (and an explicit quadratic form for distinct roots). Second, by reformulating this input power as a minimum-energy Hermite interpolation problem in the Hardy space $H^2$ and combining it with the uniqueness and vanishing-independent-component result of \cite{su2026hardy}, we prove that for every nonwhite ARMA$(p, q)$ channel of order $k = \max \{ p, q \} \ge 1$ and every $P > 0$, a genuine SK$(r)$ scheme of some order $1 \le r \le k $ attains the exact feedback capacity, and that genuine SK$(d)$ schemes approach the feedback capacity arbitrarily closely for every prescribed order $d \ge k$. The remainder of Section~\ref{sec:introduction} formulates the channel model, defines the SK$(d)$ coding class, and summarizes the Hardy-space preliminaries needed for our analysis.

\subsection{Channel Model and Notation}\label{sub:channel_model_and_notation}
Fix an average power constraint $P>0$ throughout. All logarithms are natural, and information rates are measured in nats per channel use. Let $\mathbb D\triangleq \{z\in\mathbb C:|z|<1\}$ and $\mathbb T\triangleq\{z\in\mathbb C:|z|=1\}$ denote the open unit disk and the unit circle, respectively, with closure $\overline{\mathbb D}=\mathbb D\cup \mathbb T $, and let $d\mu=d\theta/(2\pi)$ denote the normalized arc-length measure on $\mathbb T$. For any sequence $\{w_n\}_{n\ge1}$ and integers $1\le m\le n$, we write $w_m^n=(w_m,\ldots,w_n)$ and abbreviate $w^n\triangleq w_1^n$, with $w^0$ denoting the empty tuple.

We consider the discrete-time additive Gaussian channel
\begin{equation}\label{ARMA-channel}
    Y_n=X_n+Z_n, \qquad n\ge 1,
\end{equation}
where $\{X_n\}_{n\ge1}$ is the channel input process and $\{Z_n\}_{n\in\mathbb Z}$ is a real-valued, stationary, and invertible autoregressive moving-average noise process of order $(p,q)$, denoted by $\mathrm{ARMA}(p,q)$. Specifically, $\{Z_n\}_{n\in\mathbb Z}$ admits the causal, causally invertible innovation representation
$$
    Z_n=H(\mathsf{B})W_n,\qquad n\in\mathbb Z,
$$
where $\mathsf{B}$ is the backward-shift operator ($\mathsf{B}W_n=W_{n-1}$), $\{W_n\}_{n\in\mathbb Z}$ is a sequence of independent and identically distributed standard Gaussian random variables $\mathcal{N}(0,1)$, and the canonical spectral factor $H$ is the rational function
$$
H(z)=\sigma\frac{M(z)}{L(z)}, \qquad \sigma>0, \qquad M(0)=L(0)=1.
$$
Here $M$ and $L$ are coprime real polynomials of degrees $q$ and $p$, respectively, neither of which has a zero in $\overline{\mathbb D}$. Throughout, $p$ and $q$ are nonnegative integers, and $k=\max\{p,q\}$ denotes the order of the reduced rational model. The assumptions on $M$ and $L$ imply that both $H$ and its reciprocal $Q\triangleq 1/H$ are analytic on an open neighborhood of $\overline{\mathbb D}$. By Cauchy's estimates, the Taylor coefficients of both $H$ and $Q$ decay exponentially and are therefore absolutely summable. Consequently, the noise power spectral density $S_Z(e^{i\theta})=|H(e^{i\theta})|^2$ is continuous on $\mathbb T$ and bounded away from zero on $\mathbb T$, namely,
$$
    0<\min_{\zeta\in\mathbb T}S_Z(\zeta) \leq\max_{\zeta\in\mathbb T}S_Z(\zeta)<\infty.
$$
We consider the stationary solution on $\mathbb Z$, with no pre-transmission noise samples revealed to either terminal.

Under noiseless causal feedback, the channel input $X_n$ at time $n$ may depend on the message and the past channel outputs $Y^{n-1}$. Let $C_{\mathrm{FB}}(P)$ denote the feedback capacity of the ARMA$(p,q)$ Gaussian channel \eqref{ARMA-channel} under the asymptotic average power constraint
\begin{equation}\label{def:SKd-average-power}
\limsup_{N\to\infty}\frac{1}{N}\sum_{n=1}^N\mathbb{E}[X_n^2]\le P.
\end{equation}

For any square matrix, $\rho(\cdot)$ denotes its spectral radius. We use $\|\cdot\|_2$ for the Euclidean norm of a vector and the induced spectral norm of a matrix, and $\|\cdot\|_F$ for the Frobenius norm. For any real or complex matrix, $(\cdot)^\top$ denotes the ordinary (non-conjugate) transpose. We write $\ell^2(\mathbb{N})$ for the real Hilbert space of square-summable sequences indexed by $\mathbb{N}=\{1,2,\ldots\}$, equipped with the standard inner product $\langle u, v \rangle_{\ell^2} \triangleq \sum_{k=1}^\infty u_k v_k$ and norm $\|u\|_{\ell^2}$. We denote by $\mathcal{B}(\ell^2(\mathbb{N}))$ the space of bounded linear operators on $\ell^2(\mathbb{N})$. For any bounded linear operator between real Hilbert spaces, $(\cdot)^*$ denotes its adjoint and $\|\cdot\|$ its operator norm; $I_d$ denotes the $d \times d$ identity matrix and $I$ the identity operator on $\ell^2(\mathbb{N})$. For self-adjoint operators (or symmetric matrices) on the same space, $\preceq$ denotes the Loewner partial order (so that $P_1 \preceq P_2$ means $P_2 - P_1$ is positive semidefinite), and $G \succ 0$ means that the symmetric matrix $G$ is positive definite.

\subsection{The $\mathrm{SK}(d)$ Coding Scheme}

For any integer $d\ge1$, let $U=(U_1,\ldots,U_d)^\top\sim \mathcal N(0,I_d)$ be a $d$-dimensional standard Gaussian message vector independent of the noise process $\{Z_n\}_{n\in\mathbb Z}$. Given fixed real recurrence coefficients $a_1,\ldots,a_d\in\mathbb R$, define the scalar message process $V=\{V_n\}_{n\ge1}$ by
\begin{equation}\label{def:SKd-message}
V_n = U_n, \quad  1\le n\le d,\qquad V_{n+d} = a_1V_{n+d-1}+\cdots+a_dV_n, \quad n\ge 1.
\end{equation}
At each time $n\geq 1$, the transmitter knows $U$ and has access to $Y^{n-1}$ through noiseless feedback. The first $d$ channel inputs are $U_1,\ldots,U_d$. For $n>d$, the transmitter sends the estimation error of $V_n$ with respect to its MMSE estimate based on $Y^{n-1}$. Specifically,
\begin{equation}\label{def:SKd-input}
    X_n=
    \begin{cases}
        U_n, & 1\le n\le d,\\[2pt]
        V_n-\mathbb E[V_n\mid Y^{n-1}], & n\ge d+1.
    \end{cases}
\end{equation}
We refer to the pair $(V,X)$ defined by \eqref{def:SKd-message}--\eqref{def:SKd-input} as an $\mathrm{SK}(d)$ {\em coding scheme}. Because $Y_i=U_i+Z_i$ for $1\le i<n\le d$, the symbol $U_n$ is independent of $Y^{n-1}$ and hence $\mathbb E[V_n\mid Y^{n-1}]=\mathbb E[U_n]=0$ for all $1\le n\le d$. The encoding rule \eqref{def:SKd-input} therefore admits the unified form
$$
 X_n=V_n-\mathbb E[V_n\mid Y^{n-1}], \qquad n\ge 1.
$$

To analyze the recurrence \eqref{def:SKd-message} algebraically, let $e_1,\ldots,e_d$ denote the standard basis vectors of $\mathbb R^d$ and introduce the companion matrix
$$
A=\begin{pmatrix}
        0      & 1       &        & 0      \\
               & \ddots  & \ddots &        \\
        0      &         & 0      & 1      \\
        a_d    & a_{d-1} & \cdots & a_1
    \end{pmatrix}\in\mathbb{R}^{d\times d},
$$
whose characteristic polynomial is 
$$
f_A(\lambda) \triangleq \det(\lambda I_d - A) = \lambda^d - \sum_{j=1}^{d} a_j \lambda^{d-j}.
$$
Since $e_1^\top A^j=e_{j+1}^\top$ for $0\leq j<d$, it follows from the Cayley--Hamilton theorem \cite[Theorem~2.4.3.2]{HornJohnson2013} that
%Since $e_1^\top A^{i-1}=e_i^\top$ for $1\le i\le d$ and $f_A(A)=0$ by the Cayley--Hamilton theorem, the sequence $\widetilde V_n=e_1^\top A^{n-1}U$ satisfies the same recurrence and initial conditions as $\{V_n\}$, yielding the state-space representation
\begin{equation}\label{eq:message-representation}
    V_n=e_1^\top A^{n-1}U, \qquad n\ge 1.
\end{equation}

Let $\gamma_1,\ldots,\gamma_d\in \mathbb C$ denote the characteristic roots of \eqref{def:SKd-message}, or equivalently, the eigenvalues of $A$ counted with algebraic multiplicity. A characteristic root $\gamma_i$ is called \emph{unstable} if $|\gamma_i|>1$. Define the set of {\em admissible} characteristic $d$-tuples by
\begin{equation}\label{def:admissible-tuples}
    \mathcal A_d \triangleq
    \left\{
        \boldsymbol{\gamma}=(\gamma_1,\ldots,\gamma_d)\in\mathbb C^d  \ \middle|\ \min_{1\le i\le d}|\gamma_i|>1,\quad \prod_{i=1}^d(z-\gamma_i)\in\mathbb R[z]
    \right\}.
\end{equation}
The polynomial condition in \eqref{def:admissible-tuples} ensures that nonreal roots occur in complex-conjugate pairs with equal multiplicity. Each $\boldsymbol{\gamma}=(\gamma_1,\ldots,\gamma_d)\in\mathcal{A}_d$ uniquely determines the real recurrence coefficients $a_1,\ldots,a_d$ through the identity
$$
\prod_{i=1}^{d} (z - \gamma_i) = z^d - a_1 z^{d-1} - \cdots - a_d.
$$
Conversely, these coefficients $a_1,\ldots,a_d$ determine $\boldsymbol{\gamma}$ up to permutation of its entries. An SK($d$) scheme $(V,X)$ is called \emph{genuine} if all $d$ of its characteristic roots are unstable, i.e., $\boldsymbol{\gamma}\in\mathcal A_d$.

\subsection{Information Rate Capacities and Overview of Results}\label{sub:information_rate_capacities_and_overview_of_results}

For each $1\le r\le d$, let $\mathcal S_r$ denote the class of all SK($r$) schemes $(V,X)$ as $(a_1,\ldots,a_r)$ ranges over $\mathbb R^r$ and define the full SK$(d)$ class $\mathcal S_{\le d}\triangleq\bigcup_{r=1}^d\mathcal S_r$, which places no restriction on root locations. Let $\mathcal S_d^{\mathrm g}\subset \mathcal S_d$ denote the subclass of genuine SK$(d)$ schemes. For any scheme $(V,X)\in\mathcal S_{\le d}$, define its mutual information rate by
\begin{equation}\label{def:SKd-information-rate}
    \bar{I}(V;Y) \triangleq \liminf_{N\to\infty}\frac{1}{N}I(V^N;Y^N).
\end{equation}
For any scheme $(V,X)\in\mathcal S_r$ with initial message vector $U\in\mathbb R^r$, $V^N$ is a deterministic function of $U$ whose first $r$ coordinates recover $U$, so $I(V^N;Y^N)=I(U;Y^N)$ for all $N\ge r$. Define the asymptotic average input power of a scheme $(V,X) \in \mathcal{S}_{\le d}$ by
$$
  \bar{P}(X) \triangleq \limsup_{N\to\infty}\frac{1}{N}\sum_{n=1}^{N}\mathbb{E}[X_n^2].
$$
Under the power constraint $\bar P(X)\le P$, the full and genuine $\mathrm{SK}(d)$ information rate capacities are defined by
$$
C_{\mathrm{SK}(d)}(P) \triangleq \sup_{\substack{(V,X) \in \mathcal{S}_{\le d} \\ \bar{P}(X) \le P}} \bar{I}(V;Y), \qquad C^{\mathrm{g}}_{\mathrm{SK}(d)}(P) \triangleq \sup_{\substack{(V,X) \in \mathcal{S}^{\mathrm{g}}_d \\ \bar{P}(X) \le P}} \bar{I}(V;Y).
$$
These capacities satisfy
$$
 C_{\mathrm{SK}(d)}^{\mathrm g}(P) \le C_{\mathrm{SK}(d)}(P) \le C_{\mathrm{FB}}(P).
$$

The first inequality follows immediately from $\mathcal{S}_d^{\mathrm{g}} \subseteq \mathcal{S}_{\le d}$. For the second, fix any $(V,X) \in \mathcal{S}_{\le d}$ with $\bar{P}(X) \le P$, so that $(V,X) \in \mathcal{S}_r$ for some $1 \le r \le d$ with message vector $U \sim \mathcal{N}(0, I_r)$. By the linearity of Gaussian conditional expectations and the causality of~\eqref{def:SKd-input}, induction on $n$ yields
$$
  X^N = F_N U + \Gamma_N Z^N,
$$
where $F_N \in \mathbb{R}^{N\times r}$ is deterministic and $\Gamma_N \in \mathbb{R}^{N\times N}$ is deterministic and strictly lower triangular. Since $U$ is standard Gaussian and independent of $Z^N$, the pair $(F_N F_N^\top, \Gamma_N)$ is feasible in the $N$-block Cover--Pombra optimization~\cite{cover1989gaussian} at the block-average power $N^{-1}\sum_{n=1}^N \mathbb{E}[X_n^2]$. Moreover, $Y^N = F_N U + (I_N + \Gamma_N) Z^N$ with $\det(I_N + \Gamma_N) = 1$, so $h(Y^N \mid U) = h(Z^N)$ and the normalized Cover--Pombra objective for this pair equals $N^{-1}\bigl(h(Y^N) - h(Z^N)\bigr) = N^{-1}I(U;Y^N)$. For any $\varepsilon > 0$, the block-average power satisfies $N^{-1}\sum_{n=1}^N \mathbb{E}[X_n^2] \le P + \varepsilon$ for all sufficiently large $N$, whence
$$
  \frac{1}{N} I(V^N; Y^N) = \frac{1}{N} I(U; Y^N) \le C_{\mathrm{FB},N}(P+\varepsilon)
$$
for all $N \ge r$ sufficiently large, where $C_{\mathrm{FB},N}$ denotes the normalized $N$-block Cover--Pombra capacity. Taking $\liminf_{N\to\infty}$ and applying~\cite[Lem.~3.1]{kim2010feedback}, we obtain that $\bar{I}(V;Y) \le C_{\mathrm{FB}}(P+\varepsilon)$. Since $C_{\mathrm{FB}}$ is finite and concave, it is continuous on $(0,\infty)$~\cite[Prop.~3.1]{kim2010feedback}. Letting $\varepsilon \downarrow 0$ and taking the supremum over all admissible $(V,X) \in \mathcal{S}_{\le d}$, we establish $C_{\mathrm{SK}(d)}(P) \le C_{\mathrm{FB}}(P)$.

For the $\mathrm{ARMA}(p,q)$ noise model of Section~\ref{sub:channel_model_and_notation} and every $d \ge 1$, Theorem~\ref{thm:SKd-rate-power} shows that any genuine $\mathrm{SK}(d)$ scheme with admissible characteristic tuple $\boldsymbol{\gamma} = (\gamma_1,\ldots,\gamma_d) \in \mathcal{A}_d$ achieves mutual information rate $\log|\gamma_1\cdots\gamma_d|$ and characterizes its asymptotic average input power $P_d(\boldsymbol{\gamma})$ via a discrete-time Lyapunov equation. For every $P > 0$, the theorem further expresses $C_{\mathrm{SK}(d)}^{\mathrm{g}}(P)$ as the supremum of this rate over all $\boldsymbol{\gamma} \in \mathcal{A}_d$ satisfying $P_d(\boldsymbol{\gamma}) = P$. Corollary~\ref{corollary:distinct} specializes this characterization to the closed-form quadratic expression $P_d(\boldsymbol{\gamma}) = x^\top B^{-1}x$ for pairwise distinct roots, and shows that $P_d(\boldsymbol{\gamma})$ at repeated roots is its unique continuous extension within~$\mathcal{A}_d$.

In Section~\ref{sec:feedback_capacity_optimality}, we establish the feedback capacity optimality of higher-order SK schemes. Specifically, Lemma~\ref{lem:skd-power-interpolation} characterizes the asymptotic input power $P_d(\boldsymbol{\gamma})$ as the minimum energy of a Hardy-space interpolation problem that accommodates arbitrary root multiplicities. Building on this characterization, Theorem~\ref{thm:sk-capacity-attainment} shows that, for $k=\max\{p,q\}\geq 1$ and every $P>0$, there exists a genuine SK$(r)$ scheme of some order $1\leq r\leq k$ whose asymptotic average input power equals $P$ and whose mutual information rate equals $C_{\mathrm{FB}}(P)$. Furthermore, Corollary~\ref{cor:skd-capacity-equality} establishes that, for every prescribed order $d\geq k$, the feedback capacity can be approached arbitrarily closely by genuine SK$(d)$ schemes under the power constraint $P$, yielding
$$
    C_{\mathrm{SK}(d)}^{\mathrm{g}}(P) = C_{\mathrm{SK}(d)}(P) = C_{\mathrm{FB}}(P).
$$

\subsection{Hardy Spaces and the Stationary Variational Formula}\label{subsec:hardy-preliminaries}
To prepare for the Hardy-space interpolation and optimality analysis in Section~\ref{sec:feedback_capacity_optimality}, we briefly review several standard notions from Hardy space theory (see, e.g., \cite[Ch.~2]{duren1970theory}) together with Kim's stationary variational characterization of feedback capacity.

Let $H^2$ denote the complex Hardy space of analytic functions $f(z)=\sum_{n=0}^{\infty}f_nz^n$ on $\mathbb{D}$ satisfying
$$
    \|f\|_{H^2}^2 \triangleq \sum_{n=0}^{\infty}|f_n|^2<\infty.
$$
We identify functions in $H^2$ with their radial boundary values, which exist almost everywhere on $\mathbb{T}$. For $f,g\in H^2$, we use the inner product
$$
    \langle f,g\rangle_{H^2} \triangleq \sum_{n=0}^{\infty}f_n\overline{g_n} =\int_{\mathbb{T}}f\overline{g}\,d\mu.
$$
We write
$$
    zH^2\triangleq\{f\in H^2:f(0)=0\}
$$
and denote by $H^\infty$ the space of bounded analytic functions on $\mathbb{D}$, equipped with the supremum norm. For any $g \in H^\infty$ and $f \in H^2$, the product $gf$ belongs to $H^2$ and satisfies $\|gf\|_{H^2} \le \|g\|_{H^\infty}\|f\|_{H^2}$. Moreover, a function $f \in H^2$ has real Taylor coefficients if and only if $f(\bar{z}) = \overline{f(z)}$ for all $z \in \mathbb{D}$; in particular, its nonreal zeros in $\mathbb{D}$ occur in complex-conjugate pairs of equal multiplicity.

A function $\varphi\in H^\infty$ is called a \emph{Schur function} if $\|\varphi\|_{H^\infty}\leq 1$, and is called \emph{inner} if $|\varphi|=1$ almost everywhere on $\mathbb{T}$. A finite Blaschke product of degree $m$ is a function of the form
\[
    \varphi(z)  =c\prod_{j=1}^{m}  \frac{z-w_j}{1-\overline{w_j}z}, \qquad |c|=1,\quad w_j\in\mathbb{D},
\]
where the zeros $w_1,\ldots,w_m$ are counted with multiplicity. 

For any spectral density $S\in L^1(\mathbb{T})$ such that $S>0$ almost everywhere and $\log S\in L^1(\mathbb{T})$, there exists a unique normalized outer spectral factor $G_S\in H^2$ satisfying
$$
    |G_S|^2=S \quad\text{a.e. on }\mathbb{T},  \qquad G_S(0)>0,
$$
and
$$
    \log G_S(0) =\frac{1}{2}\int_{\mathbb{T}}\log S\,d\mu.
$$
Moreover, $G_S$ has no zeros in $\mathbb{D}$. In particular, the function $H$ introduced in Section~\ref{sub:channel_model_and_notation} is the normalized outer spectral factor of $S_Z$. 

Every nonzero function $F \in H^2$ satisfies $\log|F| \in L^1(\mathbb{T})$ and admits a canonical inner--outer factorization $F = \varphi G_{|F|^2}$, where $\varphi$ is an inner function and $G_{|F|^2} \in H^2$ is the normalized outer spectral factor of $|F|^2$ (see, e.g., \cite[Ch.~2]{duren1970theory}); this factorization is unique up to a unimodular constant (which is fixed once $G_{|F|^2}(0) > 0$ is imposed). In particular, when $\varphi$ is a finite Blaschke product of degree $m$ with zeros $w_1, \ldots, w_m \in \mathbb{D}$ counted with multiplicity, evaluating its product representation at the origin yields $|\varphi(0)| = \prod_{j=1}^m |w_j|$.

Under the assumptions of Section~\ref{sub:channel_model_and_notation}, Kim's stationary variational characterization of feedback capacity \cite[Theorem~3.2]{kim2010feedback} takes the form
$$
    C_{\mathrm{FB}}(P) =\sup_{S_{\mathrm{aux}},B} \frac{1}{2}\int_{\mathbb{T}} \log\left( \frac{S_{\mathrm{aux}}+|1+B|^2S_Z}{S_Z} \right)d\mu,
$$
where the supremum is taken over all nonnegative even functions $S_{\mathrm{aux}}\in L^1(\mathbb{T})$ and strictly causal filters $B\in zH^2$ with real Taylor coefficients satisfying
$$
    \int_{\mathbb{T}} \left(S_{\mathrm{aux}}+|B|^2S_Z\right)d\mu \leq P.
$$
Here $S_{\mathrm{aux}}$ denotes the power spectral density of the independent Gaussian input component. Since $S_Z$ is bounded above and bounded away from
zero, the weighted square-integrability condition $\int_{\mathbb{T}}|B|^2S_Z\,d\mu<\infty$ is equivalent to $B\in H^2$ for causal filters.

With the channel model, coding class, and spectral preliminaries in place, we turn in Section~\ref{sec:main_results} to the exact rate and power characterization of genuine $\mathrm{SK}(d)$ schemes.

\section{Rate and Power Characterization}\label{sec:main_results}
In this section, we evaluate the mutual information rate and asymptotic average input power of an arbitrary genuine $\mathrm{SK}(d)$ scheme, and obtain an exact optimization characterization of the genuine information rate capacity $C_{\mathrm{SK}(d)}^{\mathrm{g}}(P)$. 

To formulate the resulting discrete-time Lyapunov equation uniformly for repeated characteristic roots, recall that $Q(z) = 1/H(z) = \sigma^{-1}L(z)/M(z)$ is analytic on a neighborhood of $\overline{\mathbb{D}}$ with power series expansion $Q(z) = \sum_{k=0}^\infty q_k z^k$. For any admissible characteristic $d$-tuple $\boldsymbol{\gamma}=(\gamma_1,\ldots,\gamma_d)\in\mathcal A_d$, the companion matrix $A$ is invertible and $T\triangleq A^{-1}$ satisfies
$$
\rho(T)=\max_{1\le i\le d} \frac{1}{|\gamma_i|}<1.
$$
By Schur's triangularization theorem \cite[Theorem~2.3.1]{HornJohnson2013}, $T$ is unitarily similar over $\mathbb{C}$ to an upper triangular matrix with diagonal entries $\gamma_1^{-1},\ldots,\gamma_d^{-1}$, counted with algebraic multiplicity. Consequently,
$$
    \det M(T)  =\prod_{i=1}^{d}M(\gamma_i^{-1})\neq 0, \qquad \det L(T) =\prod_{i=1}^{d}L(\gamma_i^{-1})\neq 0,
$$
where the inequalities follow from the fact that neither $M$ nor $L$ has a zero in $\overline{\mathbb{D}}$. We may therefore define
$$
    H(T)\triangleq \sigma M(T)[L(T)]^{-1}, \qquad Q(T)\triangleq \frac{1}{\sigma}L(T)[M(T)]^{-1} =H(T)^{-1}.
$$
These definitions are valid for every $\boldsymbol{\gamma}\in\mathcal{A}_d$, including the case of repeated characteristic roots.

\begin{thm}\label{thm:SKd-rate-power}
For the $\mathrm{ARMA}(p,q)$ Gaussian channel \eqref{ARMA-channel} and every $d\ge1$, each genuine $\mathrm{SK}(d)$ scheme with admissible root tuple $\boldsymbol{\gamma}=(\gamma_1,\ldots,\gamma_d)\in\mathcal A_d$ achieves the mutual information rate
$$
\bar{I}(V;Y)=\log |\gamma_1\cdots\gamma_d|
$$
and has asymptotic average input power
$$
    P_d(\boldsymbol{\gamma}) \triangleq \lim_{n\to\infty}\mathbb{E}[X_n^2] =\bar{P}(X) =e_1^\top G^{-1}e_1,
$$
where $G \in \mathbb{R}^{d \times d}$ is the unique positive definite solution to the discrete-time Lyapunov equation
\begin{equation}\label{eq:Lyapunov-equation}
G - T^\top GT = T^\top C^\top CT, \qquad T = A^{-1}, \qquad C = e_1^\top Q(T).
\end{equation}
Moreover, $P_d(\boldsymbol{\gamma})$ is continuous on $\mathcal{A}_d$, and for every $P > 0$ the genuine $\mathrm{SK}(d)$ information rate capacity is
\begin{equation}\label{eq:SKd-root-optimization}
C_{\mathrm{SK}(d)}^{\mathrm{g}}(P) = \sup_{\substack{\boldsymbol{\gamma} \in \mathcal{A}_d \\ P_d(\boldsymbol{\gamma}) = P}} \log |\gamma_1 \cdots \gamma_d|.
\end{equation}
\end{thm}

When the characteristic roots are pairwise distinct, the Lyapunov characterization in Theorem~\ref{thm:SKd-rate-power} simplifies to an explicit Cauchy-matrix quadratic form, which extends continuously to repeated roots.

\begin{co}\label{corollary:distinct}
When $\gamma_1,\dots,\gamma_d$ are pairwise distinct, the asymptotic input power in Theorem~\ref{thm:SKd-rate-power} admits the explicit closed form
\begin{equation}\label{eq:SKd-distinct-root-power}
    P_d(\boldsymbol\gamma)=x^\top B^{-1}x, \qquad x_i=H(\gamma_i^{-1}),\quad B_{ij}=\frac{1}{\gamma_i\gamma_j-1},\quad 1\le i,j\le d.
\end{equation}
For repeated roots, $P_d(\boldsymbol{\gamma})$ is equivalently the unique continuous extension of this expression within $\mathcal A_d$.
\end{co}

\begin{proof}[Proof of Theorem~\ref{thm:SKd-rate-power} and Corollary~\ref{corollary:distinct}]
We first express the finite-block mutual information and the input power in terms of a normalized posterior precision matrix and establish its convergence to a
positive definite Gramian. We then derive the mutual information rate and the asymptotic input power, establish the Lyapunov representation of the Gramian, and obtain the explicit power formula for distinct roots together with its continuous extension to repeated roots. Finally, we show that replacing the power constraint $P_d(\boldsymbol{\gamma})\leq P$ by $P_d(\boldsymbol{\gamma})=P$ leaves the supremum unchanged.

Fix an admissible characteristic $d$-tuple $\bgamma = (\gamma_1,\dots,\gamma_d) \in \mathcal{A}_d$ with associated companion matrix $A\in\mathbb{R}^{d\times d}$. By~\eqref{eq:message-representation}, the message process $\{V_n\}$ satisfies
$$
V_n=e_1^\top A^{n-1}U, \qquad n\ge 1.
$$
Define the non-feedback output process $Y_n^* \triangleq V_n + Z_n$. Since $X_n=V_n-\mathbb E[V_n\mid Y^{n-1}]$ for all $n\ge1$, we have
$$
Y_n^*=Y_n+\mathbb E[V_n\mid Y^{n-1}] =e_1^\top A^{n-1}U+Z_n.
$$
We claim that for every $N \ge 1$, the random vectors $Y^N$ and $Y^{*,N}$ generate the same $\sigma$-algebra up to null sets. Indeed, $Y_1^* = Y_1$, and for each $n \ge 2$, $Y_n^*$ is a measurable function of $Y^n$; conversely, once $Y^{n-1}$ is determined from $Y^{*,n-1}$, the conditional expectation $\E[V_n \mid Y^{n-1}]$ is known and $Y_n = Y_n^* - \E[V_n \mid Y^{n-1}]$. The claim follows by induction on $N$.

Define $D_N \in \R^{N\times d}$ by
$$
D_N\triangleq\begin{bmatrix}
    e_1^\top\\ e_1^\top A\\ \vdots \\ e_1^\top A^{N-1}
\end{bmatrix},
$$
such that $Y^{*,N}=D_NU+Z^N$. Let $K_N \triangleq \Cov(Z^N)$. Because the noise power spectral density $S_Z(e^{i\theta}) = |H(e^{i\theta})|^2$ is strictly positive on $\mathbb T$, the covariance matrix $K_N$ is symmetric positive definite for every $N \ge 1$ (a uniform lower bound $\lambda_{\min}(K_N) \ge m > 0$ is established explicitly in~\eqref{eq:KN_inv_bound} below). Since $U \sim \mathcal{N}(0, I_d)$ is independent of $Z^N$, the pair $(U, Y^{*,N})$ is jointly Gaussian and the conditional distribution of $Y^{*,N}$ given $U = u$ is $\mathcal{N}(D_N u, K_N)$. Since $Y^N$ and $Y^{*,N}$ generate the same $\sigma$-algebra up to null sets, $\Cov(U \mid Y^N) = \Cov(U \mid Y^{*,N})$ almost surely, and the Gaussian posterior precision formula~\cite[eq.~(10.34)]{kay1993statistical} yields the deterministic positive definite precision matrix
\begin{equation}\label{eq:JN}
  J_N \triangleq \Cov(U \mid Y^N)^{-1} = \Cov(U \mid Y^{*,N})^{-1} = I_d + D_N^\top K_N^{-1} D_N.
\end{equation}

To evaluate the input power, observe that
$$
X_{N+1} = V_{N+1} - \E[V_{N+1} \mid Y^N] = e_1^\top A^N \bigl(U - \E[U \mid Y^N]\bigr).
$$
Taking the conditional second moment given $Y^N$ gives
\begin{equation}\label{eq:conditional-second-moment}
\mathbb E[X_{N+1}^2\mid Y^N] =e_1^\top A^N J_N^{-1}(A^N)^\top e_1.
\end{equation}
Since the right-hand side of \eqref{eq:conditional-second-moment} is deterministic by~\eqref{eq:JN}, it also equals $\E[X_{N+1}^2]$. Setting $T \triangleq A^{-1}$ and introducing the time-normalized posterior precision matrix
\begin{equation}\label{eq:def-JN-hat}
  \hat{J}_N \triangleq (T^N)^\top J_N T^N,
\end{equation}
we have $\hat{J}_N^{-1} = A^N J_N^{-1} (A^N)^\top$, and hence
\begin{equation}\label{eq:power_JNhat}
  \E[X_{N+1}^2] = e_1^\top \hat{J}_N^{-1} e_1.
\end{equation}

The same matrix determines the finite-block mutual information. For every $N \ge d$, $I(V^N; Y^N) = I(U; Y^N)$. Since the prior and posterior distributions of $U$ are Gaussian with covariances $I_d$ and $J_N^{-1}$, respectively, the differential entropy formula for Gaussian vectors~\cite[Thm.~8.4.1]{CoverThomas2006} implies
\begin{equation}\label{eq:SKd-finite-mutual-information}
\begin{aligned}
  \frac{1}{N} I(V^N; Y^N) = \frac{1}{N} I(U; Y^N) &= \frac{1}{N}\bigl(h(U) - h(U \mid Y^N)\bigr) = \frac{1}{2N} \log \det J_N \\
  &= \log|\det A| + \frac{1}{2N} \log \det \hat{J}_N,
\end{aligned}
\end{equation}
where the last equality follows from $J_N = (A^N)^\top \hat{J}_N A^N$, so that
$$
\det J_N = (\det A)^{2N} \det \hat{J}_N = |\det A|^{2N} \det \hat{J}_N.
$$
Thus, if $\hat{J}_N \to G$ for some $G \succ 0$, then it immediately follows from \eqref{eq:SKd-finite-mutual-information} that
$$
\bar{I}(V;Y)=\lim_{N\to\infty}\frac{1}{N} I(V^N; Y^N) =\log|\det A| = \log|\gamma_1 \cdots \gamma_d|
$$
and from \eqref{eq:power_JNhat} that
$$
\lim_{N\to\infty}\E[X_{N+1}^2] =e_1^\top G^{-1} e_1.
$$

It remains to identify $G$ and prove its positive definiteness. Substituting~\eqref{eq:JN} into \eqref{eq:def-JN-hat}, we obtain
$$
\hat{J}_N = (T^N)^\top T^N + (D_N T^N)^\top K_N^{-1} (D_N T^N).
$$
The $n$th row of $D_NT^N$ is $e_1^\top A^{n-1}A^{-N}=e_1^\top T^{N+1-n}$. To index these rows by their lag from time $N+1$, let $R_N \in \R^{N\times N}$ be the exchange (time-reversal) matrix with entries $(R_N)_{ij} = \mathbf{1}_{\{i+j = N+1\}}$. Then $R_N^\top = R_N^{-1} = R_N$, and
\begin{equation}\label{def:En}
    E_N\triangleq R_ND_NT^N =  \begin{bmatrix}
        e_1^\top T\\
        e_1^\top T^2\\
        \vdots\\
        e_1^\top T^N
    \end{bmatrix}.
\end{equation}
In particular, for each fixed $j \ge 1$, the $j$th row of $E_N$ is $e_1^\top T^j$ for all $N \ge j$. Letting $r_k \triangleq \Cov(Z_{n+k}, Z_n)$, real stationarity of $\{Z_n\}$ implies $r_{-k} = r_k$ and $(K_N)_{ij} = r_{i-j}$, whence
$$
  (R_N K_N R_N^\top)_{ij} = (K_N)_{N+1-i,\, N+1-j} = r_{j-i} = r_{i-j} = (K_N)_{ij}.
$$
Taking inverses gives $R_N K_N^{-1} R_N^\top = K_N^{-1}$, and therefore
\begin{equation}\label{eq:JNhat_decomp}
  \hat{J}_N = (T^N)^\top T^N + E_N^\top K_N^{-1} E_N.
\end{equation}

Since the eigenvalues of $A$ are $\gamma_1, \dots, \gamma_d$ with $|\gamma_i| > 1$, the spectral radius of $T = A^{-1}$ satisfies
$$
  \rho(T) = \max_{1 \le i \le d} |\gamma_i|^{-1} < 1.
$$
Fix $b \in (\rho(T), 1)$. By the spectral radius formula~\cite[Cor.~5.6.14]{HornJohnson2013}, it holds that
$$
\lim_{N\to\infty} \|T^N\|_2^{1/N} = \rho(T).
$$
Hence, $\|T^N\|_2 \le b^N$ for all sufficiently large $N$, so there exists a finite constant $C_b > 0$ such that
\begin{equation}\label{eq:T_decay}
  \|T^N\|_2 \le C_b b^N \qquad \text{for all } N \ge 1.
\end{equation}
Consequently,
$$
  \lim_{N\to\infty} \|(T^N)^\top T^N\|_2 = \lim_{N\to\infty} \|T^N\|_2^2 \le \lim_{N\to\infty} C_b^2 b^{2N} = 0,
$$
so by~\eqref{eq:JNhat_decomp} it suffices to determine the limit of $E_N^\top K_N^{-1} E_N$.

Define the linear map $E : \R^d \to \ell^2(\N)$ by 
$$
(Ev)_j \triangleq e_1^\top T^j v\qquad \text{for~} j \ge 1.
$$
Using Cauchy--Schwarz and~\eqref{eq:T_decay}, for every $v \in \R^d$ we have
$$
    \|Ev\|_{\ell^2}^2 =\sum_{j=1}^{\infty}|e_1^\top T^jv|^2   
    \le \left(\sum_{j=1}^{\infty}\|e_1^\top T^j\|_2^2\right) \|v\|_2^2
    \le \biggl(\sum_{j=1}^{\infty} \| T^j\|_2^2\biggr) \|v\|_2^2
    \le C_b^2\sum_{j=1}^{\infty}b^{2j} \|v\|_2^2,
$$
so $\|Ev\|_{\ell^2} \le C_E \|v\|_2$ with $C_E \triangleq C_b b / \sqrt{1-b^2} < \infty$; thus $E : \R^d \to \ell^2(\N)$ is bounded. Let $P_N : \ell^2(\N) \to \R^N$ be the coordinate restriction defined by 
$$
P_N x \triangleq (x_1, \dots, x_N)^\top.
$$
By~\eqref{def:En}, 
$$
E_N v = (e_1^\top T v, \dots, e_1^\top T^N v)^\top = P_N(Ev)\qquad \text{for all~} v \in \R^d.
$$
Thus, $E_N = P_N E$. The adjoint $P_N^* : \R^N \to \ell^2(\N)$ of $P_N$ is the zero-padding isometry
$$
  P_N^* (x_1, \dots, x_N)^\top = (x_1, \dots, x_N, 0, 0, \dots),
$$
and $\Pi_N \triangleq P_N^* P_N$ is the orthogonal projection onto the first $N$ coordinates of $\ell^2(\N)$.

We next represent $K_N$ as the $N \times N$ finite section of the infinite Toeplitz covariance operator on $\ell^2(\N)$. Note that
$$
  H(z) = \sum_{k=0}^\infty \eta_k z^k, \qquad Q(z) \triangleq H(z)^{-1} = \sum_{k=0}^\infty q_k z^k.
$$
Since $H(z)$ and $Q(z)$ are rational and analytic on an open neighborhood of $\overline{\mathbb D}$, both coefficient sequences $(\eta_k)_{k\ge 0}$ and $(q_k)_{k\ge 0}$ are absolutely summable. Let $S$ denote the unilateral shift on $\ell^2(\N)$, given by $S(u_1, u_2, \dots) = (0, u_1, u_2, \dots)$. Since $\|S\| = 1$, the causal convolution operators
$$
  L_H \triangleq \sum_{k=0}^\infty \eta_k S^k,
  \qquad
  L_Q \triangleq \sum_{k=0}^\infty q_k S^k
$$
converge absolutely in operator norm on $\mathcal{B}(\ell^2(\N))$, with coordinate action
$$
  (L_H u)_j = \sum_{k=0}^{j-1} \eta_k u_{j-k},
  \qquad
  (L_Q u)_j = \sum_{k=0}^{j-1} q_k u_{j-k},
  \qquad j \ge 1.
$$
By absolute convergence, their Cauchy product is
$$
  L_H L_Q = \sum_{m=0}^\infty \biggl(\sum_{k=0}^m \eta_k q_{m-k}\biggr) S^m = I,
$$
where the last equality follows from comparing power-series coefficients in $H(z)Q(z) = 1$. Interchanging $H$ and $Q$ gives $L_Q L_H = I$, so $L_H$ is invertible in $\mathcal{B}(\ell^2(\N))$ with $L_H^{-1} = L_Q$. Moreover, the adjoint $L_H^*$ on $\ell^2(\mathbb N)$ is given by
$$
  (L_H^* v)_j = \sum_{k=0}^\infty \eta_k v_{j+k}, \qquad j \ge 1,
$$
and analogously $(L_Q^* v)_j = \sum_{k=0}^\infty q_k v_{j+k}$.

Define the bounded self-adjoint operator $K \triangleq L_H^* L_H$ on $\ell^2(\N)$, and let $\delta_j \in \ell^2(\N)$ denote the $j$th standard basis vector. Since
$$
(L_H\delta_j)_k=\begin{cases}
0, & k<j,\\
\eta_{k-j}, & k\ge j,
\end{cases}
$$
we have for all $i, j \ge 1$,
\begin{equation}\label{eq:K_entries}
  K_{ij} = \langle \delta_i, K \delta_j \rangle_{\ell^2} = \langle L_H \delta_i, L_H \delta_j \rangle_{\ell^2} 
  = \sum_{k=\max(i,j)}^\infty \eta_{k-i} \eta_{k-j}
  = \sum_{\ell=0}^\infty \eta_\ell \eta_{\ell+|i-j|}.
\end{equation}
By the causal innovation representation $Z_n = \sum_{k=0}^\infty \eta_k W_{n-k}$ with $W_m \stackrel{\text{i.i.d.}}{\sim} \mathcal{N}(0,1)$, it holds that
$$
\Cov(Z_i, Z_j)=\sum_{\ell=0}^\infty \eta_\ell \eta_{\ell+|i-j|} \qquad \text{for~} i,j \ge 1,
$$
which, together with~\eqref{eq:K_entries}, immediately implies that $K_{ij}=\operatorname{Cov}(Z_i,Z_j)$. Consequently, $K_N$ is the leading $N\times N$ principal submatrix of $K$, namely, 
\begin{equation}\label{eq:SKd-covariance-sections-1}
K_N=P_NKP_N^*.
\end{equation}
Inverting $K = L_H^* L_H$ and using $L_H^{-1} = L_Q$ yields
\begin{equation}\label{eq:K_inv}
  K^{-1} = L_H^{-1} (L_H^{-1})^* = L_Q L_Q^*.
\end{equation}

We now establish a uniform bound on $\|K_N^{-1}\|_2$. Since $L_Q L_H = I$, every $u \in \ell^2(\N)$ satisfies $\|u\|_{\ell^2} = \|L_Q L_H u\|_{\ell^2} \le \|L_Q\| \|L_H u\|_{\ell^2}$. Setting $m \triangleq \|L_Q\|^{-2} > 0$, we obtain
$$
  \langle K u, u \rangle_{\ell^2} = \|L_H u\|_{\ell^2}^2 \ge m \|u\|_{\ell^2}^2, \qquad u \in \ell^2(\N).
$$
By \eqref{eq:SKd-covariance-sections-1}, every $x \in \R^N$ satisfies
\[
  x^\top K_N x = \langle K P_N^* x, P_N^* x \rangle_{\ell^2} \ge m \|P_N^* x\|_{\ell^2}^2 = m \|x\|_2^2,
\]
so $\lambda_{\min}(K_N) \ge m > 0$ for all $N \ge 1$. Consequently, $K_N$ is symmetric positive definite and
\begin{equation}\label{eq:KN_inv_bound}
  \|K_N^{-1}\|_2 = \frac{1}{\lambda_{\min}(K_N)} \le \frac{1}{m},
  \qquad N \ge 1.
\end{equation}

Define $B_N \triangleq P_N^* K_N^{-1} P_N$ on $\ell^2(\N)$. We prove that $B_N$ converges strongly to $K^{-1}$ on $\ell^2(\N)$ (see also~\cite[Sec.~3, p.~94]{Bottcher2022}), namely,
\begin{equation}\label{eq:BN_strong}
  \lim_{N\to\infty} \|(B_N - K^{-1}) f\|_{\ell^2} = 0
  \qquad \text{for every } f \in \ell^2(\N).
\end{equation}
To achieve \eqref{eq:BN_strong}, fix $f \in \ell^2(\N)$ and set 
$$
    u\triangleq K^{-1}f\in \ell^2(\mathbb N),\qquad u_N\triangleq K_N^{-1}P_Nf\in \mathbb R^N.
$$
Using $f = Ku$ and~\eqref{eq:SKd-covariance-sections-1}, we compute
$$
  K_N (u_N - P_N u) = P_N f - P_N K P_N^* P_N u = P_N K (I - \Pi_N) u,
$$
which, together with~\eqref{eq:KN_inv_bound} and $\|P_N\| = 1$, immediately implies that
\begin{equation}\label{eq:u_N-P-Nu-diff}%eq:uN_err
  \|u_N - P_N u\|_2 \le m^{-1} \|K\| \|(I - \Pi_N) u\|_{\ell^2}.
\end{equation}
Since $B_N f = P_N^* u_N$, $u = P_N^* P_N u + (I - \Pi_N) u$, and $P_N^*$ is an isometry, the triangle inequality and~\eqref{eq:u_N-P-Nu-diff} yield
\begin{align*}
  \|B_N f - K^{-1} f\|_{\ell^2} &\le \|P_N^*(u_N - P_N u)\|_{\ell^2} + \|(I - \Pi_N) u\|_{\ell^2} \\
  &= \|u_N - P_N u\|_2 + \|(I - \Pi_N) u\|_{\ell^2} \\
  &\le \bigl(1 + m^{-1} \|K\|\bigr)\|(I - \Pi_N) u\|_{\ell^2} \longrightarrow 0
\end{align*}
as $N \to \infty$, since $\|(I - \Pi_N) u\|_{\ell^2}^2 = \sum_{j>N} |u_j|^2 \to 0$ for $u \in \ell^2(\N)$. This proves~\eqref{eq:BN_strong}.

Passing to the $d\times d$ matrices in~\eqref{eq:JNhat_decomp}, set 
$$
G_N \triangleq E_N^\top K_N^{-1} E_N,\qquad G \triangleq E^* K^{-1} E.
$$
Since $E_N = P_N E$, we have $G_N = E^* B_N E$. For each fixed $1 \le i,j \le d$, by Cauchy--Schwarz and~\eqref{eq:BN_strong}, we obtain
$$
  \lim_{N\to\infty} |(G_N - G)_{ij}| = \lim_{N\to\infty} \bigl|\langle E e_i, (B_N - K^{-1}) E e_j \rangle_{\ell^2}\bigr|
  \le \lim_{N\to\infty} \|E e_i\|_{\ell^2} \|(B_N - K^{-1}) E e_j\|_{\ell^2} = 0.
$$
Since $d$ is fixed, it holds that
$$
    \|G_N-G\|_2 \le \|G_N-G\|_{\mathrm F} =\left(\sum_{i,j=1}^d |(G_N-G)_{ij}|^2\right)^{1/2},
$$
which immediately implies that
\begin{equation}\label{eq:convergence-GN-G}%eq:GN_conv
\lim_{N\to\infty}\|G_N-G\|_2=0.
\end{equation}

To verify that $G$ is positive definite, note that $K \preceq \|K\| I$ implies $K^{-1} \succeq \|K\|^{-1} I$. Since $D_d = I_d$, we have $E_d = R_d T^d$. Hence, for every nonzero $v \in \R^d$,
$$
  v^\top G v = \langle K^{-1} E v, E v \rangle_{\ell^2} \ge \|K\|^{-1} \|E v\|_{\ell^2}^2
  \ge \|K\|^{-1} \|E_d v\|_2^2 = \|K\|^{-1} \|T^d v\|_2^2 > 0,
$$
where the last equality uses the orthogonality of $R_d$ and the strict inequality follows from the invertibility of $T$. Thus,
$$
G \succ 0.
$$

Combining~\eqref{eq:JNhat_decomp}, \eqref{eq:T_decay}, and~\eqref{eq:convergence-GN-G}, we have
$$
  \lim_{N\to\infty}\|\hat{J}_N - G\|_2 \le \lim_{N\to\infty}\left(\|T^N\|_2^2 + \|G_N - G\|_2\right) =0.
$$
Consequently, $\hat J_N$ converges in spectral norm to the positive definite matrix $G$. Furthermore, since matrix inversion and $\log\det(\cdot)$ are continuous on the open cone of positive definite matrices,
$$
\lim_{N\to\infty}\|\hat J_N^{-1}-G^{-1}\|_2=0, \qquad \lim_{N\to\infty}\log\det\hat J_N=\log\det G.
$$
Letting $N \to \infty$ in~\eqref{eq:SKd-finite-mutual-information} yields the mutual information rate for the fixed root tuple $\bgamma$:
\begin{equation}\label{eq:SKd-fixed-root-rate}%eq:rate_limit
  \bar{I}(V; Y) = \lim_{N\to\infty} \frac{1}{N} I(V^N; Y^N) = \log|\det A| = \log|\gamma_1 \cdots \gamma_d|.
\end{equation}
Similarly,~\eqref{eq:power_JNhat} implies that
$$
\lim_{N\to\infty} \E[X_{N+1}^2] = e_1^\top G^{-1} e_1.
$$
Since $\E[X_n^2] = \E[U_n^2] = 1 < \infty$ for $1 \le n \le d$, the asymptotic average input power is
\begin{equation}\label{eq:SKd-fixed-root-power}%eq:power_limit
  P_d(\bgamma) = \lim_{N\to\infty} \frac{1}{N} \sum_{n=1}^N \E[X_n^2] = e_1^\top G^{-1} e_1.
\end{equation}

We now derive an explicit series and Lyapunov representation of $G$. First, recall that $Q(T) = \sigma^{-1} L(T)[M(T)]^{-1}$. Since $(q_k)_{k\ge 0}$ is absolutely summable and $\sup_{k\ge 0}\|T^k\|_2 < \infty$ by~\eqref{eq:T_decay}, the matrix series $\sum_{k=0}^\infty q_k T^k$ converges absolutely in spectral norm. Multiplying on the left by $M(T)$ and matching coefficients with the analytic identity $M(z)\sum_{k=0}^\infty q_k z^k = \sigma^{-1} L(z)$ on a neighborhood of $\overline{\mathbb D}$ yields $M(T)\sum_{k=0}^\infty q_k T^k = \sigma^{-1} L(T)$, and therefore
$$
  Q(T) = \sum_{k=0}^\infty q_k T^k.
$$
By~\eqref{eq:K_inv}, $G = E^* L_Q L_Q^* E = (L_Q^* E)^* (L_Q^* E)$. For every $v \in \R^d$ and $j \ge 1$, by the coordinate formula for $L_Q^*$, we obtain
$$
  (L_Q^* E v)_j = \sum_{k=0}^\infty q_k (Ev)_{j+k} = \sum_{k=0}^\infty q_k e_1^\top T^{j+k} v = e_1^\top Q(T) T^j v.
$$
Setting $C \triangleq e_1^\top Q(T) \in \R^{1\times d}$, we have 
$$
v^\top G w = \langle L_Q^* E v, L_Q^* E w \rangle_{\ell^2} = \sum_{j=1}^\infty (C T^j v)(C T^j w),\quad \text{for all~} v, w \in \R^d,
$$
and hence
\begin{equation}\label{eq:SKd-explicit-gramian}%eq:G_series
  G = \sum_{j=1}^\infty (T^j)^\top C^\top C T^j,
\end{equation}
where the series converges absolutely in spectral norm because $\sum_{j=1}^\infty \|T^j\|_2^2 < \infty$.

We next establish the Lyapunov representation of $G$ and the continuity of $P_d(\boldsymbol{\gamma})$ on $\mathcal{A}_d$. By the absolute convergence of the series in~\eqref{eq:SKd-explicit-gramian}, multiplying both sides of \eqref{eq:SKd-explicit-gramian} on the left by $T^\top$ and on the right by $T$ and shifting the summation index yields
\begin{equation}\label{eq:Lyapunov-proof}
G-T^\top G T=T^\top C^\top C T.
\end{equation}
For every $\bgamma\in\mathcal A_d$, the linear operator $\mathcal L_T(X)$ on $\R^{d\times d}$ defined by
$$
\mathcal L_T(X)\triangleq X-T^\top XT
$$
is invertible with inverse
$$
\mathcal L_T^{-1}(W)=\sum_{j=0}^\infty(T^j)^\top W T^j,
$$
which is convergent since $\rho(T)<1$. Consequently, \eqref{eq:Lyapunov-proof} uniquely determines $G$ by
$$
G=\mathcal L_T^{-1}(T^\top C^\top CT).
$$

The entries of the companion matrix $A(\bgamma)$ are continuous functions of $\bgamma$, since its coefficients $a_1,\ldots,a_d$ are, up to sign, elementary symmetric polynomials in the roots~$\bgamma$. Hence, $T(\bgamma)=A(\bgamma)^{-1}$ is continuous on $\mathcal A_d$. Moreover,
$$
C(\bgamma)=\sigma^{-1}e_1^\top L(T(\bgamma))\,[M(T(\bgamma))]^{-1}
$$
is continuous there as well. Indeed, the eigenvalues of $T(\bgamma)$ are $\gamma_i^{-1}$, and $M(\gamma_i^{-1})\ne0$ for every $i$. Thus, $M(T(\bgamma))$ is invertible, including at repeated roots. Since $T(\boldsymbol{\gamma})$ depends continuously on $\boldsymbol{\gamma}$ and $T\mapsto\mathcal L_T$ is continuous, the operator $\mathcal L_{T(\boldsymbol{\gamma})}$ depends continuously on $\boldsymbol{\gamma}$. Each such operator is invertible, so its inverse also depends continuously on $\boldsymbol{\gamma}$ by continuity of inversion in finite dimensions. It therefore follows from \eqref{eq:Lyapunov-proof} that $G(\bgamma)$ depends continuously on $\bgamma$ throughout $\mathcal A_d$. Since $G(\bgamma)$ is positive definite for every $\bgamma\in\mathcal A_d$, the power $P_d(\bgamma)=e_1^\top G(\bgamma)^{-1}e_1$ is continuous on~$\mathcal A_d$. 

We now turn to the proof of Corollary~\ref{corollary:distinct}. We first derive the explicit quadratic representation of $P_d(\boldsymbol{\gamma})$ for pairwise distinct roots by evaluating the Gramian $G$ in the eigenvector basis of $A$. The continuity established above will then allow us to extend this representation to repeated roots.

Suppose that $\gamma_1, \dots, \gamma_d$ are pairwise distinct. For $1 \le i \le d$, let 
$$
v_i \triangleq (1, \gamma_i, \dots, \gamma_i^{d-1})^\top \in \mathbb C^d
$$ 
and form the Vandermonde matrix $V \triangleq [v_1 \;\cdots\; v_d] \in \mathbb C^{d\times d}$. By the companion-matrix structure of $A$, we have $A v_i = \gamma_i v_i$, whence $T v_i = \gamma_i^{-1} v_i$. Applying the power series for $Q(T)$ to $v_i$, we have
$$
  Q(T)v_i = \sum_{k=0}^{\infty} q_k T^k v_i = \left(\sum_{k=0}^{\infty} q_k \gamma_i^{-k}\right)v_i = Q(\gamma_i^{-1})v_i.
$$
Since $C=e_1^\top Q(T)$ and $e_1^\top v_i=1$, we obtain
$$
  CT^j v_i = \gamma_i^{-j} e_1^\top Q(T)v_i = \gamma_i^{-j} Q(\gamma_i^{-1}),  \qquad j \ge 1.
$$
Evaluating the real matrix identity~\eqref{eq:SKd-explicit-gramian} on the left by $v_i^\top$ and on the right by $v_\ell$ (using ordinary, non-conjugate transposes, i.e., the complex bilinear extension of $v^\top G w$ to $\mathbb C^d$), we derive
$$
  v_i^\top G v_\ell = \sum_{j=1}^\infty (C T^j v_i)(C T^j v_\ell)
  = Q(\gamma_i^{-1}) Q(\gamma_\ell^{-1}) \sum_{j=1}^\infty (\gamma_i \gamma_\ell)^{-j}
  = \frac{Q(\gamma_i^{-1}) Q(\gamma_\ell^{-1})}{\gamma_i \gamma_\ell - 1},
$$
where the geometric series converges because $|\gamma_i \gamma_\ell| > 1$. Define 
$$
\Delta \triangleq \operatorname{diag}\bigl(Q(\gamma_1^{-1}), \dots, Q(\gamma_d^{-1})\bigr),\qquad B_{i\ell} \triangleq (\gamma_i \gamma_\ell - 1)^{-1}.
$$
Then, it holds that
$$
  V^\top G V = \Delta B \Delta.
$$
The Vandermonde matrix $V$ is invertible because $\gamma_1, \dots, \gamma_d$ are pairwise distinct~\cite[Sec.~0.9.11]{HornJohnson2013}, and $\Delta$ is invertible because $Q = 1/H$ is analytic and nonvanishing on $\overline{\mathbb D}$. Since $G \succ 0$ is invertible, $B$ is also invertible. Finally, $e_1^\top V = \mathbf{1}^\top$, where $\mathbf{1} \triangleq (1, \dots, 1)^\top \in \R^d$, so $e_1 = (V^\top)^{-1} \mathbf{1}$. Substituting into~\eqref{eq:SKd-fixed-root-power}, we obtain
$$
  P_d(\bgamma) = e_1^\top G^{-1} e_1 = \mathbf{1}^\top V^{-1} G^{-1} (V^\top)^{-1} \mathbf{1}
  = \mathbf{1}^\top (V^\top G V)^{-1} \mathbf{1}
  = \mathbf{1}^\top \Delta^{-1} B^{-1} \Delta^{-1} \mathbf{1}
  = x^\top B^{-1} x,
$$
where $x_i = Q(\gamma_i^{-1})^{-1} = H(\gamma_i^{-1})$, which establishes~\eqref{eq:SKd-distinct-root-power}.

It remains to consider repeated roots. Observe that the set of admissible tuples with pairwise distinct entries is dense in $\mathcal{A}_d$. Indeed, any repeated real root can be perturbed arbitrarily slightly into distinct real roots in $(-\infty,-1)\cup(1,\infty)$, while any repeated nonreal conjugate pair can be perturbed into distinct conjugate pairs outside $\overline{\mathbb{D}}$. These perturbations can be chosen sufficiently small to avoid collisions between distinct roots. Since $P_d$ is continuous on $\mathcal{A}_d$, it is the unique continuous extension of the distinct-root formula $x^\top B^{-1}x$ in \eqref{eq:SKd-distinct-root-power} to all of $\mathcal{A}_d$. This proves Corollary~\ref{corollary:distinct}.

Finally, we complete the proof of Theorem~\ref{thm:SKd-rate-power} by establishing the capacity characterization in \eqref{eq:SKd-root-optimization}. The definition of $C_{\mathrm{SK}(d)}^{\mathrm g}(P)$, together with \eqref{eq:SKd-fixed-root-rate} and \eqref{eq:SKd-fixed-root-power}, gives
$$
C_{\mathrm{SK}(d)}^{\mathrm{g}}(P) = \sup_{\substack{\bgamma \in \mathcal{A}_d \\ P_d(\bgamma) \le P}} \log |\gamma_1 \cdots \gamma_d|.
$$
To show that the feasible set $\{\bgamma \in \mathcal{A}_d : P_d(\bgamma) = P\}$ is nonempty for every $P > 0$ and that tightening $P_d(\bgamma) \le P$ to $P_d(\bgamma) = P$ leaves the supremum unchanged, introduce the white-noise Gram matrix
$$
G_0 \triangleq E^*E = \sum_{j=1}^{\infty} (T^j)^\top e_1 e_1^\top T^j \succ 0.
$$
Using $TA = I_d$, direct index shifting yields $A^\top G_0 A = G_0 + e_1 e_1^\top$. Taking determinants and applying the matrix determinant lemma \cite[Sec. 0.8.5.11]{HornJohnson2013}, we obtain
$$
(\det A)^2 \det G_0 = \det(A^\top G_0 A) = \det(G_0 + e_1 e_1^\top) = (\det G_0)(1 + e_1^\top G_0^{-1} e_1),
$$
whence $e_1^\top G_0^{-1} e_1 = (\det A)^2 - 1 = |\gamma_1 \cdots \gamma_d|^2 - 1$. Since $\|K\|^{-1} I \preceq K^{-1} \preceq m^{-1} I$ on $\ell^2(\mathbb{N})$, we have $\|K\|^{-1} G_0 \preceq G \preceq m^{-1} G_0$.  Reversing the Loewner order under matrix inversion \cite[Cor. 7.7.4(a)]{HornJohnson2013}, we obtain $m G_0^{-1} \preceq G^{-1} \preceq \|K\| G_0^{-1}$, and evaluating at \(e_1\) yields the two-sided power bound
\begin{equation}\label{eq:Pd-upper-lower-bound}
m(|\gamma_1 \cdots \gamma_d|^2 - 1) \le P_d(\bgamma) \le \|K\|(|\gamma_1 \cdots \gamma_d|^2 - 1), \qquad \bgamma \in \mathcal{A}_d.
\end{equation}
For any $P > 0$, choosing $\bgamma(r) = (r, \dots, r) \in \mathcal{A}_d$ with $r > 1$, we have $P_d(\bgamma(r)) \to 0$ as \(r \downarrow 1\) and $P_d(\bgamma(r)) \to \infty$ as $r \to \infty$ by~\eqref{eq:Pd-upper-lower-bound}; by continuity of $P_d(\bgamma)$ and the intermediate value theorem, $\{\bgamma \in \mathcal{A}_d : P_d(\bgamma) = P\}$ is nonempty. Furthermore, if $\bgamma \in \mathcal{A}_d$ satisfies $P_d(\bgamma) < P$, then $t\bgamma \in \mathcal{A}_d$ for all $t \ge 1$, and $t \mapsto P_d(t\bgamma)$ is continuous on $[1, \infty)$ with $P_d(\bgamma) < P$ and $P_d(t\bgamma) \ge m(t^{2d}|\gamma_1 \cdots \gamma_d|^2 - 1) \to \infty$ as $t \to \infty$. By the intermediate value theorem, there exists $t^*>1$ such that $P_d(t^*\bgamma)=P$. The corresponding rate satisfies
$$
\log |(t^*\gamma_1)\cdots(t^*\gamma_d)| = \log |\gamma_1\cdots\gamma_d| + d\log t^* > \log |\gamma_1\cdots\gamma_d|.
$$
Thus, every $\bgamma\in\mathcal A_d$ with $P_d(\bgamma)<P$ has a strictly smaller rate than some $\bgamma\in\mathcal A_d$  with power exactly $P$. It follows that tightening $P_d(\bgamma) \le P$ to $P_d(\bgamma) = P$ does not change the supremum, establishing~\eqref{eq:SKd-root-optimization} and completing the proof. 

\end{proof}

\section{Feedback Capacity Optimality}\label{sec:feedback_capacity_optimality}
In Section~\ref{sec:main_results}, we characterized the mutual information rate and asymptotic average input power of any genuine $\mathrm{SK}(d)$ scheme in terms of its characteristic roots. We now investigate whether such schemes can attain the feedback capacity $C_{\mathrm{FB}}(P)$ of the underlying $\mathrm{ARMA}(p,q)$ Gaussian channel. To bridge Theorem~\ref{thm:SKd-rate-power} with Kim's stationary variational characterization in Section~\ref{subsec:hardy-preliminaries}, observe that for any strictly causal filter $B \in zH^2$, setting $f \triangleq BH$ yields
$$
\int_{\mathbb{T}} |B|^2 S_Z \, d\mu = \|f\|_{H^2}^2, \qquad (1 + B)H = H + f.
$$
Because both $H$ and $1/H$ belong to $H^\infty$,  the map $B \mapsto BH$ is a bijection from $zH^2$ onto itself. The next lemma shows that the asymptotic average input power $P_d(\boldsymbol{\gamma})$ of a genuine $\mathrm{SK}(d)$ scheme equals the minimum $H^2$-energy of a perturbation $f \in zH^2$ such that $H + f$ vanishes at the reciprocals of the characteristic roots with at least their prescribed multiplicities.

%To this end, we first establish an equivalent characterization of the asymptotic input power as the minimum energy of a Hardy-space interpolation problem. This characterization accommodates arbitrary root multiplicities and provides the link between the SK$(d)$ coding scheme and the stationary variational formula in Section~\ref{subsec:hardy-preliminaries}.

\begin{lem}\label{lem:skd-power-interpolation}
For the ARMA$(p,q)$ Gaussian channel of Section~\ref{sub:channel_model_and_notation}, fix $d\ge1$ and an admissible root tuple $\boldsymbol{\gamma}=(\gamma_1,\ldots,\gamma_d)\in\mathcal A_d$. Let $w_1,\ldots,w_s$ be the distinct values among $\gamma_1^{-1},\ldots,\gamma_d^{-1}$, with respective multiplicities $m_1,\ldots,m_s$. Then the asymptotic average input power admits the following minimum-energy characterization:
\begin{equation}\label{eq:skd-minimum-interpolation-energy}
  \begin{aligned}
  P_d(\boldsymbol{\gamma})&=\min_{f\in zH^2}\ \|f\|_{H^2}^2\\
  \text{subject to}\quad &(H+f)^{(\ell)}(w_j)=0,\qquad
           1\le j\le s,\quad 0\le\ell<m_j.
  \end{aligned}
\end{equation}
Moreover, with $T$, $C$, and $G$ as in Theorem~\ref{thm:SKd-rate-power}, the unique minimizer has real Taylor coefficients and is given by
\begin{equation}\label{eq:lem-f-star}
f_\star(z)=-zCT(I_d-zT)^{-1}G^{-1}e_1,\qquad z\in\mathbb D.
\end{equation}
\end{lem}

\begin{proof}
Let $F=H+f$. We first verify that the matrix series defining $f(T)$ converges absolutely in the spectral norm $\|\cdot\|_2$. Since $\rho(T)<1$, we may choose $b$ such that $\rho(T)<b<1$. By the spectral radius formula,
$$
 \lim_{n\to\infty}\|T^n\|_2^{1/n}=\rho(T).
$$ 
Consequently, there exists $N\ge 1$ such that $\|T^n\|_2^{1/n}\le b$ for every $n\ge N$. Raising both sides to the $n$th power gives $\|T^n\|_2\le b^n$ for every $n\ge N$. It follows that
$$
\sum_{n=1}^{\infty}\|T^n\|_2^2 \le \sum_{n=1}^{N-1}\|T^n\|_2^2 + \sum_{n=N}^{\infty}b^{2n}
    = \sum_{n=1}^{N-1}\|T^n\|_2^2  + \frac{b^{2N}}{1-b^2}
    <\infty.
$$

Now write $f(z)=\sum_{n=1}^{\infty}f_nz^n$. Since $f\in zH^2$, its Taylor coefficients satisfy $\sum_{n=1}^{\infty}|f_n|^2=\|f\|_{H^2}^2<\infty$. For every $M\ge 1$, homogeneity of the spectral norm and the Cauchy--Schwarz inequality imply
$$
\begin{aligned}
    \sum_{n=1}^{M}\|f_nT^n\|_2 &= \sum_{n=1}^{M}|f_n|\,\|T^n\|_2 \\
    &\le \left(\sum_{n=1}^{M}|f_n|^2\right)^{1/2} \left(\sum_{n=1}^{M}\|T^n\|_2^2\right)^{1/2} \\
    &\le \|f\|_{H^2} \left(\sum_{n=1}^{\infty}\|T^n\|_2^2\right)^{1/2}.
\end{aligned}
$$
The last bound is finite and independent of \(M\). Since the partial sums on the left are nondecreasing, letting $M\to\infty$ yields $\sum_{n=1}^{\infty}\|f_nT^n\|_2<\infty$. Thus the matrix series converges absolutely. As $\mathbb{C}^{d\times d}$ is complete in the spectral norm, its sum
\begin{equation}\label{eq:Lem31-fT}
 f(T)\triangleq\sum_{n=1}^{\infty}f_nT^n
\end{equation}
is well defined.

By the companion form of $A$, we have $e_j^\top A=e_{j+1}^\top$ for $1\le j<d$. Iterating this identity gives $e_1^\top A^m=e_{m+1}^\top$ for $0\le m<d$. Since $T=A^{-1}$, it follows that
\begin{equation}\label{eq:Lem31-rows}
(e_1^\top T^k)A^{d-1} =e_1^\top A^{d-1-k} =e_{d-k}^\top,\qquad 0\le k<d.
\end{equation}
Thus, right multiplication by $A^{d-1}$ maps the rows $e_1^\top T^k$, $0\le k<d$, to the standard basis rows in reverse order. Hence, these rows $e_1^\top T^k$, $0 \le k < d$, are linearly independent. Consequently, no nonzero polynomial of degree less than $d$ annihilates $T$. Indeed, suppose that $p(z)=\sum_{k=0}^{d-1}a_k z^k$ satisfies $p(T)=0$. Multiplying this identity on the left by $e_1^\top$ gives $\sum_{k=0}^{d-1}a_k e_1^\top T^k=0$. The linear independence of these rows forces $a_0=\cdots=a_{d-1}=0$, as desired. 

By the Cayley--Hamilton theorem, the characteristic polynomial $\chi_T$ annihilates $T$. Since no nonzero polynomial of degree less than $d$ annihilates $T$, the minimal polynomial $\mu_T$ has degree $d$. As $\mu_T$ divides $\chi_T$ and both are monic of degree $d$, we have $\mu_T=\chi_T$. For each eigenvalue $w_j$, the exponent of $z-w_j$ in $\chi_T$ is the sum of the sizes of the Jordan blocks associated with $w_j$, whereas its exponent in $\mu_T$ is the largest of these sizes. Both exponents equal $m_j$. Hence there is exactly one Jordan block associated with $w_j$, and its size is $m_j$. 

Let $J_j=w_jI_{m_j}+N_j$ denote the Jordan block of $T$ associated with $w_j$, where $N_j$ is the $m_j\times m_j$ matrix with ones on the first superdiagonal and zeros elsewhere. Since $N_j^{m_j}=0$, the Taylor formula for $F$ on this block implies
$$
F(J_j)=\sum_{\ell=0}^{m_j-1}\frac{F^{(\ell)}(w_j)}{\ell!}\,N_j^\ell, \qquad N_j^0=I_{m_j}.
$$
For $0\le\ell<m_j$, the first row of $N_j^\ell$ is the $(\ell+1)$st standard basis row of $\mathbb C^{m_j}$, where $N_j^0=I_{m_j}$. Hence, $I_{m_j},N_j,\ldots,N_j^{m_j-1}$ are linearly independent. The expansion of $F(J_j)$ therefore shows that $F(J_j)=0$ if and only if $F^{(\ell)}(w_j)=0$ for every $0\le\ell<m_j$. Since $F(T)$ is similar to $\operatorname{diag}(F(J_1),\ldots,F(J_s))$, it vanishes if and only if these derivative conditions hold for every $j$. More specifically, 
\begin{equation}\label{eq:Lem31-FT0}
F(T)=0 \quad\Longleftrightarrow\quad (H+f)^{(\ell)}(w_j)=0, \quad 1\le j\le s,\;0\le\ell<m_j.
\end{equation}

We next show that $F(T)=0$ is equivalent to $e_1^\top F(T)=0$. The forward implication is immediate. Conversely, suppose that $e_1^\top F(T)=0$. Since $F(T) = H(T) + f(T)$ is given by an absolutely convergent power series in $T$ by \eqref{eq:Lem31-fT}, it commutes with every nonnegative integer power of $T$. Consequently, for $0\leq k<d$,
$$
    e_1^\top T^k F(T)  =e_1^\top F(T)T^k  =0.
$$
Stacking these identities yields
$$
    \begin{pmatrix}
        e_1^\top\\
        e_1^\top T\\
        \vdots\\
        e_1^\top T^{d-1}
    \end{pmatrix}  F(T)=0.
$$
The matrix multiplying $F(T)$ on the left is invertible because its rows are linearly independent by \eqref{eq:Lem31-rows}. Hence, $F(T) = 0$, as desired.

Recall that $Q(T)=H(T)^{-1}$ and $C=e_1^\top Q(T)$ by Theorem~\ref{thm:SKd-rate-power}. Since $Q(T)$ is invertible, the condition $e_1^\top F(T)=0$ is equivalent to $e_1^\top F(T)Q(T)=0$. Moreover, $F(T)$ and $Q(T)$ commute, as both are analytic functions of $T$. Using \eqref{eq:Lem31-fT}, we obtain 
$$
\begin{aligned}
e_1^\top F(T)Q(T) &=e_1^\top Q(T)F(T)\\
&=e_1^\top Q(T)\big(H(T)+f(T)\big)\\
&=e_1^\top+Cf(T)\\
&=e_1^\top+\sum_{n=1}^{\infty}f_nCT^n.
\end{aligned}
$$
Combining \eqref{eq:Lem31-FT0} with the preceding equivalences, the interpolation conditions in \eqref{eq:skd-minimum-interpolation-energy} are equivalent to the linear constraint
\begin{equation}\label{eq:Lem31-linear-rn}
 \sum_{n=1}^{\infty}f_nr_n=-e_1^\top, \qquad r_n\triangleq CT^n.
\end{equation}

By the Gramian representation \eqref{eq:SKd-explicit-gramian} established in Section~\ref{sec:main_results}, we have
\begin{equation}\label{eq:Lem31-G}
G=\sum_{n=1}^{\infty}r_n^\top r_n\succ0.
\end{equation}
Furthermore, since $G$ is real symmetric and positive definite, we may define
\begin{equation}\label{eq:Lem31-fstar}
 u\triangleq G^{-1}e_1, \qquad f_{\star,n}\triangleq-r_nu,\quad n\geq1.
\end{equation}
Note that $r_n$ and $u$ are real, so that $f_{\star,n}\in\mathbb R$ for every $n\geq1$. Moreover, by \eqref{eq:Lem31-G} and \eqref{eq:Lem31-fstar},
\begin{equation}\label{eq:Lem31-norm}
\begin{aligned}
    \sum_{n=1}^{\infty}|f_{\star,n}|^2 &=\sum_{n=1}^{\infty}u^\top r_n^\top r_nu\\
    &=u^\top Gu\\
    &=e_1^\top G^{-1}e_1\\
    &=P_d(\boldsymbol{\gamma}),
\end{aligned}
\end{equation}
where the last equality follows from Theorem~\ref{thm:SKd-rate-power}. In particular, the coefficients $f_{\star,n}$ are square-summable, and hence
$$
f_\star(z)\triangleq \sum_{n=1}^{\infty}f_{\star,n}z^n \in zH^2.
$$
Furthermore, since $r_n u = u^\top r_n^\top$, using \eqref{eq:Lem31-G} and \eqref{eq:Lem31-fstar} yields
$$
\begin{aligned}
    \sum_{n=1}^{\infty}f_{\star,n}r_n &=-\sum_{n=1}^{\infty}u^\top r_n^\top r_n\\
    &=-u^\top G\\
    &=-e_1^\top.
\end{aligned}
$$
By \eqref{eq:Lem31-linear-rn}, $f_\star$ satisfies all the interpolation conditions in~\eqref{eq:skd-minimum-interpolation-energy}.

It remains to establish the optimality and uniqueness of $f_\star$. To this end, let $f(z)=\sum_{n=1}^{\infty}f_nz^n\in zH^2$ be any feasible function and set
$$
a(z)\triangleq f(z)-f_\star(z) =\sum_{n=1}^{\infty}a_nz^n, \qquad a_n\triangleq f_n-f_{\star,n}.
$$
Since both $f$ and $f_\star$ satisfy \eqref{eq:Lem31-linear-rn}, we have
$$
 \sum_{n=1}^{\infty}a_nr_n  =\sum_{n=1}^{\infty}f_nr_n -\sum_{n=1}^{\infty}f_{\star,n}r_n =0.
$$
Since $f_{\star,n} \in \mathbb{R}$, using \eqref{eq:Lem31-fstar} implies
$$
\begin{aligned}
    \langle a,f_\star\rangle_{H^2} &=\sum_{n=1}^{\infty} a_n\overline{f_{\star,n}}\\
    &=-\left(\sum_{n=1}^{\infty}a_nr_n\right)u\\
    &=0.
\end{aligned}
$$
Thus, $a$ is orthogonal to $f_\star$ in $H^2$. By \eqref{eq:Lem31-norm} and the Pythagorean theorem,
$$
\begin{aligned}
    \|f\|_{H^2}^2 &=\|f_\star\|_{H^2}^2+\|a\|_{H^2}^2\\
    &=P_d(\boldsymbol{\gamma}) +\sum_{n=1}^{\infty}|a_n|^2\\
    &\geq P_d(\boldsymbol{\gamma}),
\end{aligned}
$$
with equality if and only if $a_n=0$ for every $n\geq1$, or equivalently, $f=f_\star$. This proves that $f_\star$ is the unique minimizer in~\eqref{eq:skd-minimum-interpolation-energy}. 

Finally, since $\rho(zT)=|z|\rho(T)<1$ for every $z\in\mathbb D$, the matrix geometric series implies that
$$
\sum_{n=1}^{\infty}(zT)^n  =zT(I_d-zT)^{-1}.
$$
Consequently, by \eqref{eq:Lem31-fstar},
$$
\begin{aligned}
    f_\star(z) &=\sum_{n=1}^{\infty}f_{\star,n}z^n\\
    &=-C\left(\sum_{n=1}^{\infty}(zT)^n\right) G^{-1}e_1\\
    &=-zCT(I_d-zT)^{-1}G^{-1}e_1,
\end{aligned}
$$
which completes the proof.
\end{proof}

Lemma~\ref{lem:skd-power-interpolation} directly links the zeros of $(1+B)H$ inside $\mathbb{D}$ to the input power of a genuine $\mathrm{SK}$ scheme. Specifically, if $f = BH$ for a feasible strictly causal filter $B \in zH^2$, then any nonempty finite conjugation-invariant multiset of zeros of $(1+B)H$ in $\mathbb{D}$ (counted with multiplicity) specifies an admissible tuple of characteristic roots, namely, their reciprocals, whose associated genuine $\mathrm{SK}$ scheme has asymptotic average input power at most $\|BH\|_{H^2}^2$. Exploiting this link together with the uniqueness of the stationary variational optimizer \cite[Cor.~2.5]{su2026hardy}, we now prove that for every nonwhite $\mathrm{ARMA}(p,q)$ Gaussian channel of order $k = \max\{p,q\} \ge 1$, the feedback capacity is attained by a genuine $\mathrm{SK}$ scheme of order at most $k$.

\begin{thm}\label{thm:sk-capacity-attainment}
For the ARMA$(p,q)$ Gaussian channel of Section~\ref{sub:channel_model_and_notation} with $k=\max\{p,q\}\geq 1$, and for every $P>0$, there exist an integer $1\leq r\leq k$ and an admissible tuple $\bgamma\in\mathcal A_r$ such that
$$
P_r(\bgamma)=P,\qquad \log|\gamma_1\cdots\gamma_r|=C_{\mathrm{FB}}(P).
$$
\end{thm}

\begin{proof}
Since $M$ and $L$ are coprime and $k\geq 1$, the noise spectrum $S_Z=|H|^2$ is nonwhite. Moreover, by the assumptions of Section~\ref{sub:channel_model_and_notation}, $S_Z$ is rational and bounded away from zero. Consequently, by \cite[Corollary 2.5]{su2026hardy}, the variational characterization of feedback capacity in \cite[Theorem 3.2]{kim2010feedback} admits a unique maximizing pair $(0,B^*)$, where $B^*\in zH^2$ has real Taylor coefficients and satisfies
$$
\|B^*H\|_{H^2}^2\leq P.
$$
Let $F^*\triangleq(1+B^*)H$, and let $G_{\mathrm{out}}$ be the normalized outer spectral factor of the corresponding output spectrum $S_Y^*=|F^*|^2$ such that $G_{\mathrm{out}}(0)>0$ and $|G_{\mathrm{out}}|^2=S_Y^*$ almost everywhere on $\mathbb T$. Define
\begin{equation}\label{eq:phi-proof-def}
\varphi\triangleq\frac{F^*}{G_{\mathrm{out}}}.
\end{equation}
By \cite[Lemma 3.2, (36)–(37)]{su2026hardy}, $\varphi$ is an inner function with real Taylor coefficients and satisfies
\begin{equation}\label{eq:proof-feedback-skd-arma-phi-0}
\varphi(0) =\frac{H(0)}{G_{\mathrm{out}}(0)} =e^{-C_{\mathrm{FB}}(P)} \in(0,1).
\end{equation}

For a polynomial $h$ of degree $n$, let $h^\sharp(z)\triangleq z^nh(1/z)$ denote its reversed polynomial. Following the construction in the proof of \cite[Theorem 4.4]{su2026hardy}, define
$$
\beta(z)\triangleq z^{k+1-p}\frac{L^\sharp(z)}{L(z)}.
$$
Then, $\beta$ is a finite Blaschke product of degree $k+1$ with real Taylor coefficients and $\beta(0)=0$. Moreover, on $\mathbb T$,
$$
\beta(z)\overline{H(z)} =\sigma z^{k+1-q}\frac{M^\sharp(z)}{L(z)} \in zH^\infty.
$$
Consequently, as in \cite[(68)–(69)]{su2026hardy}, we have 
\begin{equation}\label{eq:proof-feedback-skd-arma-H-bH2}
H\perp\beta H^2.
\end{equation}

We claim that $\varphi$ is a finite Blaschke product of degree at most $k$. To this end, apply the iterative Schur reduction in \cite[Appendix B.2, Step 1]{su2026hardy} to $\varphi$ at the $k+1$ zeros of $\beta$, counted with multiplicity. If a unimodular Schur parameter occurs at step $j\leq k+1$, then \cite[(93) and (95)]{su2026hardy} implies that $\deg\varphi=j-1\leq k$.

Suppose, to the contrary, that all $k+1$ Schur parameters lie in $\mathbb D$. Since the Schur reduction operator defined in \cite[Appendix B.1]{su2026hardy} satisfies $R_{a,-w}(-f)=-R_{a,w}(f)$, the same holds for $-\varphi$. Applying the boundary-normalized interpolation construction in \cite[Appendix B.2, Steps 3--5]{su2026hardy} to $\varphi$ and $-\varphi$, respectively, and negating the latter interpolant, we obtain two finite Blaschke products $\Theta_+$ and $\Theta_-$ with real Taylor coefficients satisfying
\begin{equation}\label{eq:proof-feedback-skd-arma-Theta}
(\Theta_\pm-\varphi)/\beta\in H^\infty, \qquad \Theta_\pm(1)=\pm1.
\end{equation}
Since $\beta(0)=0$, we have $\Theta_\pm(0)=\varphi(0)$. Together with \eqref{eq:proof-feedback-skd-arma-phi-0} and $1/H\in H^\infty$, this implies that
$$
B_\pm\triangleq \frac{\Theta_\pm G_{\mathrm{out}}}{H}-1 \in zH^2.
$$
Both filters have real Taylor coefficients and induce the same output spectrum as $B^*$, since
$$
|(1+B_\pm)H|^2 =|\Theta_\pm G_{\mathrm{out}}|^2 =|G_{\mathrm{out}}|^2 =S_Y^*
$$
almost everywhere on \(\mathbb T\).

Furthermore, by~\eqref{eq:proof-feedback-skd-arma-H-bH2}--\eqref{eq:proof-feedback-skd-arma-Theta}, $(\Theta_\pm-\varphi)G_{\mathrm{out}} \in\beta H^2$, and hence
$$
\langle\Theta_\pm G_{\mathrm{out}},H\rangle_{H^2} = \langle\varphi G_{\mathrm{out}},H\rangle_{H^2}.
$$
It follows that
$$
\begin{aligned}
\|B_\pm H\|_{H^2}^2
&=\|\Theta_\pm G_{\mathrm{out}}-H\|_{H^2}^2\\
&=\|G_{\mathrm{out}}\|_{H^2}^2+\|H\|_{H^2}^2-2\operatorname{Re}
\langle\Theta_\pm G_{\mathrm{out}},H\rangle_{H^2}\\
&=\|\varphi G_{\mathrm{out}}-H\|_{H^2}^2\\
&=\|B^*H\|_{H^2}^2.
\end{aligned}
$$
Since $\Theta_+(1)\neq\Theta_-(1)$, we have $\Theta_+\not\equiv\Theta_-$ and hence $B_+\not\equiv B_-$. Thus, $(0,B_+)$ and $(0,B_-)$ are two distinct maximizing pairs, contradicting the uniqueness established in \cite[Corollary 2.5]{su2026hardy}. This proves the claim.

Let $w_1,\ldots,w_r$ denote the zeros of $\varphi$, counted with multiplicity. By~\eqref{eq:proof-feedback-skd-arma-phi-0} and the preceding claim, $1\leq r\leq k$ and $w_i\neq0$ for every $i$. Since $\varphi$ has real Taylor coefficients, its nonreal zeros occur in conjugate pairs of equal multiplicity. Consequently, $$
\bgamma\triangleq(w_1^{-1},\ldots,w_r^{-1}) \in\mathcal A_r.
$$
By Theorem~\ref{thm:SKd-rate-power} and~\eqref{eq:proof-feedback-skd-arma-phi-0}, the corresponding genuine SK\((r)\) scheme achieves the mutual information rate
$$
\begin{aligned}
\log|\gamma_1\cdots\gamma_r| &=-\sum_{i=1}^r\log|w_i|\\
&=-\log|\varphi(0)|\\
&=C_{\mathrm{FB}}(P).
\end{aligned}
$$
Moreover, since $B^*\in zH^2$ and $H\in H^\infty$, we have $f\triangleq B^*H\in zH^2$. By~\eqref{eq:phi-proof-def},
$$
H+f=(1+B^*)H=\varphi G_{\mathrm{out}}.
$$
Since $G_{\mathrm{out}}$ is outer and hence nonvanishing in $\mathbb D$, the functions $H+f$ and $\varphi$ have precisely the same zeros in $\mathbb D$, with the same multiplicities. Thus, $f$ satisfies all the interpolation constraints in~\eqref{eq:skd-minimum-interpolation-energy}. Applying Lemma~\ref{lem:skd-power-interpolation} yields
$$
P_r(\bgamma) \leq\|B^*H\|_{H^2}^2 \leq P.
$$

Finally, if $P_r(\bgamma)<P$, the scaling argument in the proof of Theorem~\ref{thm:SKd-rate-power} yields some $t>1$ such that $P_r(t\bgamma)=P$. The corresponding genuine SK$(r)$ scheme would achieve the rate
$$
\begin{aligned}
\log|(t\gamma_1)\cdots(t\gamma_r)| &=\log|\gamma_1\cdots\gamma_r|+r\log t\\
&>C_{\mathrm{FB}}(P),
\end{aligned}
$$
contradicting $C_{\mathrm{SK}(r)}^{\mathrm g}(P)\leq C_{\mathrm{FB}}(P)$. Hence, $P_r(\bgamma)=P$, completing the proof.
\end{proof}

Since $\mathcal{S}_r^{\mathrm{g}} \subseteq \mathcal{S}_{\le d}$ for every $d \ge k$, Theorem~\ref{thm:sk-capacity-attainment} immediately yields $C_{\mathrm{SK}(d)}(P) = C_{\mathrm{FB}}(P)$. However, the capacity-attaining order $r$ in Theorem~\ref{thm:sk-capacity-attainment} may be strictly smaller than a prescribed order $d \ge k$. The following corollary shows that, by adjoining $d - r$ additional unstable characteristic roots sufficiently close to the unit circle, genuine $\mathrm{SK}(d)$ schemes can still approach $C_{\mathrm{FB}}(P)$ arbitrarily closely under the same power constraint.

\begin{co}\label{cor:skd-capacity-equality}
For the ARMA$(p,q)$ Gaussian channel of Section~\ref{sub:channel_model_and_notation} with $k=\max\{p,q\}\geq1$, for every $P>0$ and every integer $d\geq k$,
\begin{equation}\label{eq:cor-skd-cfb}
C_{\mathrm{SK}(d)}^{\mathrm g}(P) =C_{\mathrm{SK}(d)}(P) =C_{\mathrm{FB}}(P).
\end{equation}
\end{co}

\begin{proof}
Fix $P>0$ and an integer $d\geq k$. For any $0<P'<P$, Theorem~\ref{thm:sk-capacity-attainment} guarantees the existence of an integer $1\leq r\leq k$ and an admissible tuple $\bgamma\in\mathcal A_r$ satisfying
\begin{equation}\label{eq:proof-P-prime}
P_r(\bgamma)=P', \qquad \log|\gamma_1\cdots\gamma_r| =C_{\mathrm{FB}}(P').
\end{equation}
Let $f_\star$ be the unique minimizer in Lemma~\ref{lem:skd-power-interpolation} associated with $\bgamma$. Then,
$$
\|f_\star\|_{H^2}^2=P_r(\bgamma)=P'.
$$
Moreover, since $\rho(T)<1$, the matrix $I_r-zT$ is invertible for every $z\in\overline{\mathbb D}$. Hence, by \eqref{eq:lem-f-star} in Lemma~\ref{lem:skd-power-interpolation}, $f_\star$ is a rational function analytic on a neighborhood of $\overline{\mathbb D}$, and therefore $f_\star\in H^\infty$.

Let $m=d-r$. For $a\in(0,1)$, define
$$
D_a(z)\triangleq \left(\frac{a-z}{a(1-az)}\right)^m
$$
and
\begin{equation}\label{eq:def-f-a}
f_a(z)\triangleq D_a(z)\bigl(H(z)+f_\star(z)\bigr)-H(z).
\end{equation}
Since $0<a<1$, $D_a$ is analytic on a neighborhood of $\overline{\mathbb D}$, and hence $D_a\in H^\infty\subseteq H^2$. Moreover, since $D_a(0)=1$, we have $f_a\in zH^2$. Furthermore, by~\eqref{eq:def-f-a}, it holds that
$$
H+f_a=D_a(H+f_\star).
$$
Since the multiplicity of a zero of a product of analytic functions is the sum of the corresponding multiplicities of the factors, $H+f_a$ retains all the prescribed zeros of $H+f_\star$, counted with multiplicity, and gains $m$ additional zeros at $a$, counted with multiplicity. Consequently, $f_a$ satisfies the interpolation constraints in~\eqref{eq:skd-minimum-interpolation-energy} associated with the augmented admissible tuple $\boldsymbol{\gamma}^{(a)}$ defined by
$$
\bgamma^{(a)} \triangleq \left(\gamma_1,\ldots,\gamma_r, \underbrace{a^{-1},\ldots,a^{-1}}_{m}\right) \in\mathcal A_d.
$$
By Lemma~\ref{lem:skd-power-interpolation}, 
\begin{equation}\label{eq:proof-P-d}
P_d(\bgamma^{(a)})\leq\|f_a\|_{H^2}^2.
\end{equation}

On the other hand, since $|D_a(z)|=a^{-m}$ for every $z\in\mathbb T$ and $D_a(0)=1$, we obtain
$$
\|D_a-1\|_{H^2}^2 =\|D_a\|_{H^2}^2+1 -2\operatorname{Re}D_a(0)=a^{-2m}-1,
$$
which implies that
$$
\begin{aligned}
\|f_a-f_\star\|_{H^2} &=\|(D_a-1)(H+f_\star)\|_{H^2}\\
&\leq\|H+f_\star\|_{H^\infty} \sqrt{a^{-2m}-1}\\
&\longrightarrow0,\qquad \text{as~} a\uparrow1.
\end{aligned}
$$
Consequently, by~\eqref{eq:proof-P-prime}, we obtain
$$
\lim_{a\uparrow1}\|f_a\|_{H^2}^2 =\|f_\star\|_{H^2}^2=P'<P.
$$
This, together with \eqref{eq:proof-P-d}, immediately implies that $P_d(\bgamma^{(a)})\leq P$ for all $a$ sufficiently close to one. Since $\boldsymbol{\gamma}^{(a)}\in\mathcal A_d$, it follows from the definition of $C_{\mathrm{SK}(d)}^{\mathrm g}(P)$ that
$$
\begin{aligned}
C_{\mathrm{SK}(d)}^{\mathrm g}(P)\ge \log\left| \prod_{i=1}^d\gamma_i^{(a)} \right| =\log|\gamma_1\cdots\gamma_r|-m\log a =C_{\mathrm{FB}}(P')-m\log a \geq C_{\mathrm{FB}}(P').
\end{aligned}
$$
Combining this with the inequalities established in Section~\ref{sub:information_rate_capacities_and_overview_of_results}, we obtain
$$
C_{\mathrm{FB}}(P') \leq C_{\mathrm{SK}(d)}^{\mathrm g}(P) \leq C_{\mathrm{SK}(d)}(P) \leq C_{\mathrm{FB}}(P).
$$
Letting $P'\uparrow P$ and using the continuity of $C_{\mathrm{FB}}(P)$ on $(0,\infty)$ \cite[Proposition 3.1]{kim2010feedback} establishes~\eqref{eq:cor-skd-cfb}, and completes the proof.
\end{proof}

\bibliographystyle{ieeetr}
\bibliography{SKd}

\end{document}